\documentclass[showpacs,aps,prd,amssymb,superscriptaddress,notitlepage,nofootinbib,
preprint]{revtex4-2}
\usepackage{graphicx}
\usepackage{amsmath}
\usepackage{amsfonts}
\usepackage{bm}
\usepackage[colorlinks=true]{hyperref}
\usepackage[all]{hypcap}
\usepackage[utf8]{inputenc}
\usepackage{url}

\usepackage{float}
\usepackage{xcolor}
\usepackage{multirow}
\usepackage{mathtools}
\usepackage{tikz}

\hypersetup{
    colorlinks,
    citecolor=[rgb]{0.16,0.53,0.80},
    linkcolor=[rgb]{0.16,0.03,0.50},
}

\usepackage{graphicx,color}

\def\be{\begin{equation}}
\def\ee{\end{equation}}
\def\bea{\begin{eqnarray}}
\def\eea{\end{eqnarray}}
\def\ptl{\partial}

\begin{document}

\thispagestyle{empty}

\centerline{\Large{ \bf Pauli sum rules after Higgs boson
discovery}}
\medskip
\centerline{S.L. Cherkas $^a$, V.L. Kalashnikov$^b$}
\medskip
\centerline{$^a$\it Institute for Nuclear Problems, Belarus State
University} \centerline{\it Minsk 220006, Belarus}
\medskip
\centerline{$^b$\it  Department of Physics,}\centerline{\it
Norwegian University of Science and Technology,}\centerline{\it
H{\o}gskoleringen 5, Realfagbygget, 7491, Trondheim, Norway}
\medskip
\centerline{\small Submitted: August 3, 2026}

\smallskip

{\fontsize{10}{11}\selectfont Pauli sum rules are reconsidered in
light of the Higgs mechanism for particle mass generation within a
five-vector theory of gravity framework. Two mass-moment
conditions are retained and modified by explicitly separating the
Higgs contribution. Within the restricted minimal ansatz used for
the numerical examples---additional bosonic states only, grouped
into two mass levels, with no new fermions--- the equations
solutions require at least eight additional bosonic degrees of
freedom. This is a conditional statement about the adopted
spectral ansatz rather than a unique prediction of the full
beyond-Standard-Model spectrum. Various realizations are discussed
as illustrative benchmarks, including local family symmetry
$SU(3)_F$ or a hidden non-Abelian sector.

\smallskip

{\fontsize{10}{11}\selectfont {\bf Keywords:} zero point
fluctuations; vacuum energy; new particles beyond standard model}

\smallskip

\section{Introduction}

In the frame of General Relativity (GR), any energy density
influences the universe's expansion. This also concerns the
zero-point energy density of the quantum fields. Sum rules
\cite{Pauli1971} have been suggested to exclude this influence by
mutual compensation of the contributions from fermions and bosons
in each term of the vacuum energy density. This was done before
discussions about supersymmetry and before the common acceptance
of the renormalization procedure. After the development of a
renormalization technique, Pauli sum rules become less accurate,
because one could exclude vacuum energy density by some
renormalization \cite{akhmedov,Andrianov2007,Albareti2014}.
Nevertheless, sum rules in a Pauli version remain a subject of
discussion
\cite{Kamenshchik2007,alberghi2008,Visser18,Visser2019}. After the
suggestion of the Higgs particle, vacuum fluctuations are widely
discussed in relation
\cite{altarel,frasca2020,popovic2002,BASS2020135351,PhysRevD055010,Degrassi2012,zoller2014,Elia2012,ISIDORI2001387,Buttazzo2013}
to the Higgs mechanism of particle mass generation. In particular,
Veltman's sum rule was introduced
\cite{Velt,Bian2013,PhysRevD035048,Mondrag2021,Masina2013}.

Here, we move away from the GR paradigm and work within the
framework of a five-vector theory of gravity (FVT)
\cite{Vesti,Haridasu2020}, which allows an arbitrary choice of the
reference energy density level. In other words, the Hamiltonian
constraint in this theory is not exactly zero but satisfied up to
some constant. Besides, we do not use a renormalization procedure.
That is, in this paper, we believe that the energy density of
zero-point fluctuations actually exists. The purpose of the
present work is not to construct a unique ultraviolet-complete
extension of the standard model. Rather, we ask a narrower
question: what constraints on additional bosonic degrees of
freedom follow if the two Pauli-type mass moments retained in the
present FVT/Higgs framework are imposed literally? The resulting
sum rules constrain moments of a spectrum, not the spectrum
uniquely. Therefore, all statements below about a minimal number
of new states or characteristic masses are to be understood as
conditional on the explicitly stated  ansatz. This distinction is
essential when comparing algebraic sum-rule analysis with
realistic model building.

\section{Pauli sum rules}
Pauli sum rules \cite{Pauli1971} suggested to exclude the
influence of the zero point fluctuations on the universe expansion
include four relations:

\bea
\sum_{boson}i=\sum_{ferm} i, \label{m1}
\\
\sum_{boson}m_i^2=\sum_{ferm}m_i^2, \label{m2}
\\
\sum_{boson}m_i^4=\sum_{ferm}m_i^4, \label{m4}
\\
\sum_{boson}m_i^4\ln m_i=\sum_{ferm}m_i^4\ln m_i, \label{m4l}
\eea
where index $i$ implies summation over all bosonic and fermionic
degrees of freedom, including kind of particle,  spin, color, etc.
In the expanding flat universe with the metric
\be
 ds^2=g_{\mu\nu}dx^\nu dx^\mu =a^2(\eta)\left(d\eta^2-d\bm
x^2\right), \label{int}
\ee
vacuum energy of a single massive boson field is written as
 \bea
\rho_v=\frac{1}{4 \pi^2a^4}\int_0^{k_{max}}k^2\sqrt{k^2+a^2m^2}
dk\approx \frac{1}{16\pi^2}
\biggl(\frac{k_{max}^4}{a^4}+~~~~~~~~~~~~~\nonumber\\\frac{ m^2
k_{max}^2}{a^2}+\frac{m^4}{8}
\left(1+2\ln\left(\frac{m^2a^2}{4k_{max}^2}\right)\right)\biggr),~
\label{mass}
\eea
where ultraviolet cut off $k_{max}\sim M_p$ of comoving momentums
at a level of a Planck mass $M_p$ is implied \cite{Haridasu2020}.
For a single massive fermion with spin $1/2$, there will be a
minus sign and a multiplier $2$ in front of the expression
(\ref{mass}). Here the factor $2$ refers to a two-component
spin-$1/2$ field; for a charged  Dirac fermion the factor is $4$,
as used below for the top-quark contribution. The terms in the
expression (\ref{mass}) have different dependence on the scale
factor $a$. First term corresponds to the energy density of
``invisible'' radiation $\rho \sim M_p^4/a^4$. To cancel these
terms, supersymmetry is needed, which corresponds to an equal
number of bosonic and fermionic degrees of freedom. There is no
experimental evidence for supersymmetric particles, and here we
assume the absence of equality of bosonic and fermionic degrees of
freedom. In FVT gravity, uniform energy density corresponding to
the first term in (\ref{mass}) does not influence the universe
expansion and we retain the second (\ref{m2}) and third (\ref{m4})
Pauli sum rules. The fourth logarithmic rule (\ref{m4l}) will not
be used below, because the Higgs-based treatment developed in
Sec.~III does not yield it as an independent consistency
condition.

For clarity, the sums are over \emph{physical degrees of freedom}.
Equivalently, one may write the supertrace \cite{Visser2019}
schematically
\be
\mathrm{Str}\,f(m^2)=\sum_i(-1)^{2s_i}d_i\,f(m_i^2)= \sum_{\rm
bosons} d_i f(m_i^2)- \sum_{\rm fermions} d_i f(m_i^2),
\label{supertrace_def}
\ee
where \[ d_i=
\begin{cases}
1, & \text{for a real scalar field},\\[2mm]
2, & \text{for a complex scalar field},\\[2mm]
3, & \text{for a massive vector boson},\\[2mm]
4, & \text{for a charged Dirac fermion},
\end{cases}.
\] denotes the physical degeneracy. Thus, a real scalar counts as one degree of freedom, a massive vector as three, and a Dirac fermion as four before color or other multiplicities are included. In Sec.~IV, the integers $N_A$ and $N_B$ denote such bosonic degrees of freedom, not necessarily the number of distinct particle species. Keeping this bookkeeping explicit prevents a spectral interpretation from being conflated with the algebraic weights that enter the sum rules.

\section{Vacuum energy density and Higgs mechanism of particle mass
generation}

After the discovery of the Higgs boson, it is desirable to account
explicitly for the mechanism of particle mass generation. The
standard model of particle physics is based on the gauge group
\[
SU(3)_C \times SU(2)_L \times U(1)_Y,
\]
and the mechanism of  mass generation can be described in terms of
a single complex scalar Higgs doublet. The Higgs doublet contains
four real scalar degrees of freedom. After spontaneous electroweak
symmetry breaking, three of them become the longitudinal
polarization states of the massive \(W^\pm\) and \(Z\) gauge
bosons. At the same time, the remaining degree of freedom
corresponds to the physical Higgs boson. Let us write a schematic
action functional of the standard model in the form of
\bea
S=\int \Biggl(\frac{1}{2}\ptl_\mu\phi\,
g^{\mu\nu}\ptl_\nu\phi+V(\phi)
-{\frac{1}{2}W^+_{\mu\nu}W^{\mu\nu}}
+{g_W^2}\phi^2{W^+_\mu W^{\mu}}-\nonumber\\
\frac{1}{4}Z_{\mu\nu} Z^{\mu\nu}+ \frac{g_Z^2}{2}\phi^2 Z^\mu
Z_\mu+i\bar \psi\gamma^\mu D_\mu \psi- g_f \phi \bar \psi
\psi\Biggl)\sqrt{g}\,d^4 x, \label{action}
\eea
where the Higgs field $\bm \Phi$ is taken in the unitary gauge
$\bm \Phi=\{0,\phi/\sqrt{2}\}$, $g=|\det g_{\mu\nu}|$,
$g_{\mu\nu}$ is space-time metric tensor, $W_{\mu\nu}=\ptl_\mu
W_\nu -\ptl_\nu W_\mu $, and $Z_{\mu\nu}=\ptl_\mu Z_\nu -\ptl_\nu
Z_\mu $. As one could see, the quantity $g_i \phi$ plays the role
of ``effective mass'' $m_i$ for the vector boson and fermion
fields. We will use this fact in our heuristic model to calculate
the vacuum energy density. Let us  begin with the only field
$\phi$ described in the metric (\ref{int}) by the Lagrangian
density:
\bea
\mathcal L=\left(\frac{1}{2}\ptl_\mu\phi\,
g^{\mu\nu}\ptl_\nu\phi+\frac{1}{2}\mu^2\phi^2-\frac{1}{4}\lambda
\phi^4\right)\sqrt{g}= ~~~~~~~~~~~~~~~~~~~\nonumber\\
=\frac{a^2}{2}\left({\phi^{\prime
2}}-(\bm\nabla\phi)^2\right)+a^4\left(\frac{1}{2}\mu^2\phi^2-\frac{1}{4}\lambda
\phi^4\right), \label{lag}
\eea
where $\mu$ (the dimension of mass) and $\lambda$ (dimensionless)
are the parameters of the Higgs potential $V(\phi)$. Hamiltonian
density, corresponding to (\ref{lag}) takes the form
\be
\mathcal H=\phi^\prime\frac{\ptl \mathcal L}{\ptl
\phi^\prime}-\mathcal L=\frac{a^2}{2}\left({\phi^{\prime
2}}+(\bm\nabla\phi)^2\right)+a^4\left(\frac{1}{4}\lambda
\phi^4-\frac{1}{2}\mu^2\phi^2\right). \label{H}
\ee

The problem consists of quantizing the scalar field and
calculating the mean value {$\langle 0|\hat{\mathcal H}|0\rangle$}
of the energy density in the vacuum state. An approximate method
is used here \cite{fer1982211} to obtain the vacuum state. Let us
explain it with an example of a single nonlinear oscillator. To
find the approximate function of the vacuum state, the wave
function of the vacuum state of a harmonic oscillator is taken,
but its frequency is considered as a free parameter. Then, the
energy of the nonlinear oscillator in this state is calculated,
and a minimum over frequency is found. The condition of a minimum
allows for determining this frequency. In a quantum field, we have
a number of coupled nonlinear oscillators and need to find the
minimum of the energy density over all frequencies.

We will consider a relatively slow universe expansion and write
the operator of the scalar field in the form \cite{Birrel1982}
\be
\hat \phi=\phi_0(\eta) +\sum_{\bm k}\frac{1}{a\sqrt{2\omega_{\bm
k}}}\left( \hat {\mbox{a}}_{\bm k}e^{i\bm k\bm r-i\int\omega_{\bm
k}(\eta)d\eta}+\hat{\mbox{a}}^+_{\bm k}e^{-i\bm k\bm
r+i\int\omega_{\bm k}(\eta)d\eta}\right), \label{qpole}
\ee
where the creation and annihilation operators satisfy the relation
$[{\hat{\mbox{a}}}_{\bm k},\, {\hat{\mbox{a}}}^+_{\bm k}]=1$,
$\phi_0$ is the condensate of the scalar field, and $\omega_{\bm
k}$ are the frequencies of the field oscillators to be determined.
Let us determine a state {$|0\rangle$}, such that
{$\hat{\mbox{a}}_{\bm k}|0\rangle=0$}. This state is not the
vacuum state, before frequencies $\omega_{\bm k}$ is determined by
minimization, and only after minimization of the energy density,
this state is some approximation of the vacuum state. Calculation
of the mean energy density according to (\ref{H}), (\ref{qpole})
over state {$|0\rangle$} gives
\be
a^4\rho_{v}={\langle0|\hat{\mathcal H}|0\rangle}=\frac{1}{4}
\left(\sum_{\bm k}\omega_{
k}+\frac{k^2-a^2(\mu^2-3\lambda\phi_0^2)}{\omega_{
k}}\right)+\frac{3}{16 }\lambda\left(\sum_{\bm
k}\frac{1}{\omega_k}\right)^2+\frac{\lambda
a^4}{4}\phi_0^4-\frac{\mu^2a^4}{2}\phi_0^2, \label{expden}
\ee
where it is taken into account that
\bea
{\langle0|\hat \phi^2|0\rangle}=\phi_0^2+\frac{1}{2a^2}S,
~~~~{\langle0|\hat
\phi^4|0\rangle}=\phi_0^4+\frac{3}{a^2}\phi_0^2S+\frac{3}{4a^4}S^2,\\
~~~~S=\sum_{\bm
k}\frac{1}{\omega_k}.~~~~~~~~~~~~~~~~~~~~~~~~~~~~~~~~~~~\nonumber
\eea

Let us find the instantaneous minimum of the expression
(\ref{expden}) by equating the derivatives to zero: $\frac{\ptl
\rho_{v}}{\ptl \omega_{k}}=0$, $\frac{\ptl \rho_{v}}{\ptl
\phi_{0}}=0$. As a result, the following equations arise
\bea
\omega_k^2-k^2-3  \lambda a^2 \phi_0^2+a^2 \mu ^2-\frac{3 \lambda
S}{2}=0,
\label{forom}\\
\phi_0^2=\frac{2a^2\mu^2-3S\lambda }{2a^2\lambda}. \label{forphi}
\eea
Substituting (\ref{forphi}) into (\ref{forom}) allows obtaining
the dispersion equation for frequency:
\be
\omega_k^2=k^2+2a^2\mu^2-3S\lambda. \label{disp}
\ee
The last term in (\ref{disp}) represents the quantum contribution
to
 the Higgs boson mass
\be
m_H^2=2\mu^2-3S\lambda/a^2 \label{bosH}. \ee The quantity $S$ is
calculated explicitly:
\bea
S(m_H)=\sum_{\bm
k}\frac{1}{\sqrt{k^2+a^2m_H^2}}=\frac{1}{2\pi^2}\int_0^{k_{max}}\frac{k^2dk}{\sqrt{k^2+a^2m_H^2}}=~~~~~~~~~~~~~~~~~~~~~~~~~~~~~~
\nonumber\\\frac{1}{8\pi^2}\left(2k_{max}\sqrt{k_{max}^2+a^2m_H^2}+2a^2m_H^2\ln\frac{a\,
m_H}{k_{max}+\sqrt{k_{max}^2+a^2m_H^2}}\right)\approx
\nonumber\\
\frac{1}{32\pi^2} \left(8 k_{max}^2+4 a^2m_H^2 \left(1+2\ln
\frac{a m_H}{2 k_{max}}\right)-\frac{3a^4
m_H^4}{k_{max}^2}\right). \label{eqh}
\eea
Further, we have to take into account other particles of the
standard model. In our heuristic model, we proceed only from the
fact that the coupling of the particles with the Higgs field is
equivalent to some ``effective mass'' of a particle
$m_i(\phi)=g_i\phi$, where $g_i$ is the interaction constant.
Thus, we calculate the vacuum energy density with this effective
mass to obtain an additional effective potential

\bea
{a^4V_{i,\mathrm{eff}}(\phi)}=a^4\rho_{vi}=\frac{1}{4
\pi^2}\int_0^{k_{max}}k^2\sqrt{k^2+a^2m_i^2(\phi)}dk\approx\frac{1}{16\pi^2}
\biggl({k_{max}^4}+\nonumber\\{a^2m_i^2(\phi) k_{max}^2}+\frac{a^4
m_i^4(\phi)}{8}
\left(1+4\ln\left(\frac{m_i(\phi)a}{2k_{max}}\right)\right)\biggr).
\label{ri}
\eea
After adding this quantity to expression (\ref{H}) one could see,
that  the potential term has the same form, but with the effective
interaction constants
\bea
\tilde\lambda(a,\phi)=\lambda+\frac{(1+4\ln(\frac{a \phi}{2
k_{max}}))}{32\pi^2}\left(\sum_ {i \ne H} g_{\mbox{\tiny
bos}\,i}^4- g_{\mbox{\tiny
ferm}\,i}^4\right)+\nonumber\\
\frac{1}{8\pi^2}\left(\sum_{i \ne H} g_{\mbox{\tiny bos}\,i}^4\ln
g_{\mbox{\tiny bos}\,i}
 - g_{\mbox{\tiny ferm}\,i}^4\ln g_{\mbox{\tiny
ferm}\,i}\right),\label{new0}\\
\tilde \mu^2(a)=\mu^2-\frac{k_{max}^2}{8 \pi^2a^2}\left(\sum_{i
\ne H} g_{\mbox{\tiny bos}\,i}^2- g_{\mbox{\tiny
ferm}\,i}^2\right), \label{new}
\eea
where the sum over fermions and bosons includes all the particles
except the Higgs boson. According to (\ref{new0}),
 (\ref{new}), the Higgs boson mass (\ref{bosH}) is redefined  as
\be
m_H^2=2\tilde \mu^2(a)-\frac{3 S\tilde \lambda}{a^2},
\label{mass3}
\ee
and, with $S$ given by (\ref{eqh}), we come to:
\be
m_H^2=2\tilde\mu^2-\frac{3\tilde\lambda }{32\pi^2} \left(\frac{8
k_{max}^2}{a^2}+4 m_H^2 \left(1+2\ln \frac{a\, m_H}{2
k_{max}}\right)-\frac{3a^2 m_H^4}{k_{max}^2}\right).
\label{newrel}
\ee

 Sum rules arise from (\ref{newrel}) in demand that the Higgs boson mass does not depend on the scale factor and does not contain large Planck mass quantities. The quantity $2\tilde\mu^2$ in (\ref{newrel})  contains large quantity $\sim k_{max}^2\sim M_p^2$ according to equation (\ref{new}) and, besides, depends on $\sim a^{-2}$. To compensate for these effects in the Higgs mass, one needs firstly to exclude dependence on the scale factor in $\tilde\lambda$ by the requirement
\be
\sum_ {i \ne H} g_{\mbox{\tiny bos}\,i}^4- g_{\mbox{\tiny
ferm}\,i}^4=0. \label{l4}
\ee
In contrast to the conventional Pauli rule, summation does not
include the Higgs boson. Under this condition $\tilde\lambda$ does
not depend on the scale factor now, we could exclude the
dependence on $a^{-2}$ in (\ref{newrel}) by the demand
\be
{\frac{1}{3}\left(\sum_{i \ne H}
 g_{\mbox{\tiny bos}\,i}^2-
g_{\mbox{\tiny ferm}\,i}^2\right)}=-\tilde \lambda. \label{16}
\ee
The factor $1/3$ originates from the coefficient of the
$k_{\max}^2/a^2$ term in Eq.~(\ref{newrel}).
 Taking into account that the condensate field $\phi_0$ is given by (\ref{forphi}), but with the tilded quantities, the Higgs boson mass could be rewritten as
\be
m_H^2=2{\phi_0^2}{\tilde \lambda}. \label{exhi}
\ee
 Multiplying (\ref{16}) by $\phi_0^2$ leads to
\be
{\frac{1}{3}\left(\sum_{i \ne H}
 m_{\mbox{\tiny bos}\,i}^2-
m_{\mbox{\tiny ferm}\,i}^2\right)}=-m_H^2/2, \label{16z}
\ee
instead of the original Pauli sum rule (\ref{m2}).
 With this placement, expanding Eq.~(\ref{16z}) over the heavy Standard-Model content (top quark, $W$, and $Z$) reproduces Eq.~(\ref{result10}) below.
Here we assume heuristically (more rigorously, we have to obtain
dispersion equations for every particle) that $m_i\equiv
g_i\phi_0$. Analogously, multiplication (\ref{l4}) by $\phi_0^4$
gives
\be
\sum_ {i \ne H} m_{\mbox{\tiny bos}\,i}^4- m_{\mbox{\tiny
ferm}\,i}^4=0. \label{l4a}
\ee
 This sum rule replaces the Pauli sum rule (\ref{m4}). The sum
rules (\ref{16z}),  (\ref{l4a}) arise as conditions to exclude
dependence of the Higgs boson mass on a large quantity
$k_{max}\sim M_p$ and on the scale factor $a$.

It is important to state the mathematical scope of these two
relations. If the unknown sector contains bosonic degrees of
freedom with $x_j=m_j^2$ and degeneracies $d_j$, then
Eqs.~(\ref{16z}) and (\ref{l4a}) fix only two moments,
schematically $\sum_j d_jx_j=C_2$ and $\sum_jd_jx_j^2=C_4$, after
the known standard model contributions are subtracted. For more
than two independent mass levels, these moment constraints do not
reconstruct a unique spectrum. Consequently, a lower bound on the
number of new degrees of freedom or a statement about individual
masses requires an additional ansatz concerning spins,
degeneracies, the presence or absence of new fermions and scalars.
In Sec.~IV we make this ansatz explicit and presenting numerical
examples.

However, we are not able to exclude the dependence on $\ln a$ in
(\ref{newrel}) completely here, although this dependence is
relatively weak, because $|\ln a| \ll |\ln \frac{m_H}{k_m}|$ for
not very small $a$. Possibly,  the potential with quadratic and
quartic terms only is too oversimplified and, at least, the term
$\phi^4\ln \phi$  has to be included initially, but this strongly
complicates calculations. It should also be noted that the last
term in (\ref{newrel}) is strongly suppressed, because it contains
$m_H^2/M_p^2$ if $k_{max}\sim M_p$  \cite{Haridasu2020}.

Thus we have the general equations (\ref{expden})-(\ref{bosH}),
but have to imply tilded quantities $\tilde \mu$ and $\tilde
\lambda$ there, because the contribution of the other particles
has been taken into account. Let us calculate the energy density
using (\ref{expden}).
 Expressing $\tilde \mu^2$ from (\ref{newrel}),
$\phi_0^2$ from (\ref{exhi}) and substituting
 them to (\ref{expden}) gives
\bea
a^4\rho_v=\frac{k_{max}^4}{16\pi^2}\left(1-\frac{3 \tilde \lambda
}{16 \pi ^2}\right)-\frac{a^2 {k_{max}}^2 m_H^2 \Biggl(6 \tilde
\lambda \ln \left(\frac{{a m_H}}{{ 4 k_{max}}}\right)+3\tilde
\lambda +8 \pi
^2\Biggr)}{256 \pi ^4}-~~~~~~~\nonumber\\
\frac{a^4 m_H^4}{1024 \pi ^4 } \Biggl(12 \tilde \lambda \ln
\left(\frac{2{m_H}}{k_{max}}\right) \ln \left(\frac{8
{m_H}}{a^2k_{max}}\right)+12 \tilde \lambda  \ln
^2\left(\frac{2}{a}\right)+\nonumber\\12 \tilde \lambda \ln
\left(\frac{a {m_H}}{4
   k_{max}}\right)+64 \pi ^2 \ln
    \left(\frac{a k_{max}
   }{2 {m_H}}\right)+3\tilde \lambda+40 \pi ^2 +\frac{64 \pi
   ^4}{\tilde \lambda }\Biggr).
   \label{final}
\eea
This expression for the energy density does not produce any sum
rules. First term in (\ref{final}) does not contribute to the
universe expansion in a framework of FVT gravity
\cite{Vesti,Haridasu2020}. Next term $\sim a^2 {k_{max}}^2 m_H^2$
turns to zero when
\be
\tilde \lambda=-\frac{8 \pi ^2}{3 \left(2 \ln
\left(\frac{a}{4}\right)+2 \ln
\left(\frac{{m_H}}{{k_{max}}}\right)+1\right)}. \label{lamm}
\ee
The value of $\tilde \lambda$ can be chosen arbitrarily, as the
value of  $\lambda$ from (\ref{new0}) is not determined by any
observations, so no sum rules arise from (\ref{lamm}). However,
this $\tilde \lambda$ depends on $\ln a$ in contrast to equation
(\ref{new0}) under equation (\ref{l4}). This is a flaw of our
heuristic theory, which, it seems,
 can be trusted up
to a logarithm $a$. It should be noted that we use a comoving
momentum cutoff of the order of the Planck mass here. Sometimes, a
physical momentum cut off $p_{max}=k_{max}/a$ is used  \cite
{Maggiore2011}, which is more appropriate for the renormalization
procedure.

\section{New bosons}

\subsection{Scope and assumptions of the minimal bosonic solutions}

The Higgs boson has a mass $m_H\simeq125~\mathrm{GeV}$, while the
heaviest Standard-Model states relevant for the present mass
moments are the top quark, $m_t=173.2~\mathrm{GeV}$, the charged
vector boson, $m_W=80.4~\mathrm{GeV}$, and the neutral vector
boson, $m_Z=91.2~\mathrm{GeV}$. In the numerical estimate, lighter
Standard-Model masses are neglected. This approximation is
particularly well motivated for the fourth moment, but it should
be kept in mind when interpreting sharp integer thresholds.

To obtain transparent benchmark solutions of Eqs.~(\ref{16z}) and
(\ref{l4a}), we now adopt a deliberately restricted ansatz: (i)
the unknown contribution is purely bosonic; (ii) no additional
fermions are introduced; (iii) the new bosonic degrees of freedom
are grouped into two mass levels $m_A$ and $m_B$ with non-negative
integer weights $N_A$ and $N_B$; and (iv) these weights count
physical degrees of freedom according to
Eq.~(\ref{supertrace_def}). The resulting statements about the
minimal number of states are therefore conditional on this ansatz
and are not general theorems about arbitrary BSM spectra.

The two modified sum rules then give
\bea
\frac{3}{2}m_H^2+N_A m_{A}^2+N_B m_{B}^2+6m_W^2+3m_Z^2=12m_t^2, \label{result10}\\
N_A m_{A}^4+N_B m_{B}^4+6m_W^4+3m_Z^4=12m_t^4. \label{result11}
\eea
Within this two-mass, boson-only ansatz, real positive solutions
exist only when $N_A+N_B\geq8$. This threshold is not merely a
numerical accident of the two-level parametrization: it follows
from the Cauchy--Schwarz inequality. Writing the right-hand sides
of Eqs.~(\ref{result10}) and (\ref{result11}) after subtracting
the known Standard-Model contributions as $\sum_j N_jm_j^2=C_2$
and $\sum_jN_jm_j^4=C_4$, with $N_j\geq0$ and $m_j^2\geq0$, one
has
\[
C_2^2=\left(\sum_jN_jm_j^2\right)^2
\leq\left(\sum_jN_j\right)\left(\sum_jN_jm_j^4\right)
=(N_A+N_B)C_4,
\]
so that $N_A+N_B\geq C_2^2/C_4$. With the masses adopted here,
$C_2^2/C_4\simeq7.2$, hence $N_A+N_B\geq8$.  Hence, the robust
statement from the present calculation is that at least eight
additional bosonic degrees of freedom are required in this
specific minimal ansatz. It does not imply eight distinct particle
species, nor does it imply that every new mass must exceed $m_H$.
Indeed, for $N_A=7$ and $N_B=1$, the two branches are
$m_A=173~\mathrm{GeV}$, $m_B=253~\mathrm{GeV}$ and
$m_A=196~\mathrm{GeV}$, {$m_B=63~\mathrm{GeV}$}. The second branch
explicitly demonstrates why a universal claim that all new bosons
are heavier than the Higgs would be too strong.


For comparison, the original Pauli sum rules (\ref{m2}),
(\ref{m4}):
\bea
m_H^2+N_A m_{A}^2+N_B m_{B}^2+6m_W^2+3m_Z^2=12m_t^2,\\
m_H^4+N_A m_{A}^4+N_B m_{B}^4+6m_W^4+3m_Z^4=12m_t^4,
\label{result2}
\eea
which have two solutions at $N_A=7$, $N_B=1$: $m_A=179~GeV$,
$m_B=236~GeV$ or $m_A=195~GeV$, $m_B=121~GeV$.

\subsection{Scalar-sector illustrations}

A natural question is how the required additional bosonic degrees
of freedom might be realized in extensions of the standard model
\cite{khlopov2018,Khlopov2021xnw}. A two-Higgs-doublet model adds
four physical scalar states relative to the standard model
\cite{Swiezewska}; therefore, by itself, it does not saturate the
present $N_A+N_B\geq8$ benchmark. Likewise, the six real degrees
of freedom of an additional complex scalar triplet in the minimal
type-II seesaw construction \cite{Antusch2019} do not by
themselves saturate this restricted benchmark. These observations
should not be read as exclusions of the corresponding quantum
field theories: additional particles can alter the moment balance.

With two additional scalar doublets, a three-Higgs-doublet model
contains eight additional physical scalar degrees of freedom
relative to the standard model. It can therefore realize the
minimal counting used here. As an illustrative two-mass grouping,
$N_A=N_B=4$ in Eqs.~(\ref{result10}) and (\ref{result11}) gives
$m_A\simeq151~\mathrm{GeV}$ and $m_B\simeq213~\mathrm{GeV}$. This
establishes compatibility with the two mass-moment constraints at
the level of the present ansatz; it is not, by itself, a complete
phenomenological validation of a specific 3HDM potential, vacuum
structure, or collider benchmark \cite{Coleppa2026}.

\subsection{$SU(3)_F$-based vector realizations: local family symmetry and a hidden-sector interpretation}

The sum-rule analysis motivates additional bosonic degrees of
freedom, but it does not select a unique gauge completion. The
$SU(3)$-based constructions below should therefore be viewed as
illustrative realizations rather than unique completions.

Flavor symmetry of quark and lepton generations can be described
by the $SU(3)_{F}$ group, which has eight generators $\bm t_a$. To
introduce this symmetry locally, eight vector fields are required,
with a covariant derivative
\be
D_\mu=\ptl_\mu+i g_{F}\, \bm t_a \bm {\mathcal A}_\mu^{a}.
\label{family_covariant}
\ee
Family gauge bosons generically induce flavor-changing currents
specifying  the smallness of $g_F$ according to the experimental
restrictions. Sometimes, $SU(3)_{F}$ local symmetry is used to
explain neutrino masses and hierarchy of quark masses
\cite{Bao2015,Grinstein2010}. For this aim two additional Higgs
field, Yukawa couplings of these fields to quark and leptons and
additional heavy fermions are introduced \cite{Bao2015}. These
studies find symmetry-breaking scales of order $300~\mathrm{TeV}$
and lightest family-gauge-boson masses of order
$100~\mathrm{TeV}$. Here, our only aim is to complete the Standard
Model relative sum rules. Thus, it is sufficient to introduce one
additional complex scalar triplet $\Phi_F$ with a nonzero vacuum
expectation value, which realizes the breaking pattern $SU(3)_F\to
SU(2)_F$. Therefore, five gauge bosons become massive, three
remain massless, five of the six real scalar degrees of freedom
are eaten as Goldstone modes, and one physical  scalar remains. In
the present sum-rule bookkeeping, this corresponds to $N_a=15$ for
the five massive vectors and $N_b=1$ for the extra scalar. The
illustrative solution of Eqs.~(\ref{result10}) and
(\ref{result11}) then gives approximately
$m_a\simeq110~\mathrm{GeV}$ and $m_b\simeq300~\mathrm{GeV}$.

A distinction must be made between a genuine local family symmetry
$SU(3)_F$ acting on the known quark and lepton generations and a
hidden non-Abelian symmetry $SU(3)_X$ under which Standard-Model
fields are neutral, and communication with the visible sector can
proceed through a Higgs portal. A minimal  scalar potential
illustrating this possibility is
\be
\begin{split}
V(\Phi_H,\Phi_X)=&-\mu_H^2\Phi_H^\dagger
\Phi_H+\lambda_H(\Phi_H^\dagger \Phi_H)^2
-\mu_X^2\Phi_X^\dagger\Phi_X+\lambda_X(\Phi_X^\dagger\Phi_X)^2\\
&+\lambda_{HX}(\Phi_H^\dagger \Phi_H)(\Phi_X^\dagger\Phi_X),
\end{split}
\label{portal_potential}
\ee
where $\Phi_X$ generates the hidden-vector masses and
$\lambda_{HX}$ mixes the hidden  mode with the observed Higgs
sector. In this interpretation, the five massive vectors are
candidates for vector dark matter and the three massless gauge
bosons are dark-radiation-like degrees of freedom. More complete
hidden-vector constructions, including fully broken $SU(3)_X$
models with a richer scalar sector are known
\cite{Baek2013,Karam2016}. Certainly, any
 Higgs-portal realization
must also satisfy existing Higgs signal-strength and
invisible-decay constraints
\cite{ATLASInvisible2023,ATLASProperties2024}.

\subsection{Electroweak-Higgs-linked vector masses as an effective ansatz}

Let us finally consider a deliberately phenomenological
possibility in which vector masses are  linked to the electroweak
Higgs field through terms of the form
\be
\Delta\mathcal L_{\mathrm{eff}}=\sum_a\frac{g_a^2}{2}\phi^2
\bm{\mathcal A}_\mu^{a}\bm{\mathcal A}^{a\mu}.
\label{effective_vector_higgs}
\ee
For a genuine local $SU(3)_F$ gauge symmetry the Standard-Model
Higgs does not automatically carry family charge, thus
equation~(\ref{effective_vector_higgs}) violates this symmetry
explicitly.

Within the present vector-only two-mass ansatz, no solution with
fewer than three massive vector bosons is found, because
$N_A+N_B\le 6$. As a benchmark with three massive vectors, take
$N_A=6$ (two vectors of equal mass, $2\times3$ degrees of freedom)
and $N_B=3$ (one vector with a different mass).
Eqs.~(\ref{result10}) and (\ref{result11}) give two branches,
\[
(m_a,m_b)=(140,227)~\mathrm{GeV},~~~(m_a,m_b)=(202,95)~\mathrm{GeV},\qquad
\]
In the first branch, all three massive vectors lie above the Higgs
mass, while five additional vectors are taken massless. A
heavy-vector decay into Higgs boson and two massless vector
(``Higgs from nothing'') are suppressed by need of $\mathcal
A^a\mathcal A^b\mathcal A^b$ vertex, that is   by smallness of
$g_F$.

The second branch  imply an invisible on-shell decay of the
$125~\mathrm{GeV}$ Higgs. The diagonal interaction in
Eq.~(\ref{effective_vector_higgs}) would generate an $h\,\mathcal
A^a\mathcal A^a$ vertex, for which the two-body channel
$h\to\mathcal A^b\mathcal A^b$ requires $2m_b<m_H$; this condition
is not satisfied for $m_b=95~\mathrm{GeV}$. A decay into one
massive and two massless vector would again require an additional
vertex $\mathcal A^a\mathcal A^b\mathcal A^b$. Thus, Higgs decay
``into nothing'' is suppressed.

However, let us take $N_a=15$ (five vectors of equal mass) and
$N_b=6$ (two vector with another mass). One vector remains
massless. The unique solution is
\[
m_a=40~\mathrm{GeV},~~~m_b=203~\mathrm{GeV},
\]
which allows standard model Higgs decay into two invisible vector
$40.3~\mathrm{GeV}$ particle. Thus, unsuppressed decay of Higgs
``into nothing'' is still possible. Concerning another values of
$N_a$ and $N_b$,  for instance, $N_a=18$ (six vectors of equal
mass) and $N_b=6$ (two vector with another mass) give
\[
m_a=37~\mathrm{GeV},~~~m_b=204~\mathrm{GeV},
\]
whereas
 $N_a=15$ (five vectors of equal mass),
 $N_b=9$ (three vector with another mass) or  $N_a=12$ (four
vectors of equal mass),  $N_b=9$ (three vector with another mass)
give no solution at all.

\section{Conclusion}
Within the  FVT/Higgs framework developed here, the conventional
Pauli mass-moment relations are replaced by Eqs.~(\ref{16z}) and
(\ref{l4a}), in which the physical Higgs contribution is treated
explicitly. These two relations constrain the second and fourth
moments of the particle-mass spectrum, although  do not determine
a unique BSM spectrum.

When the unknown contribution is restricted to additional bosonic
states grouped into two mass levels, with no new fermions and with
the heaviest Standard-Model states retained in the numerical
balance, real positive solutions require $N_A+N_B\geq8$. The
resulting statement is therefore conditional but nontrivial:
within this minimal ansatz, at least eight additional bosonic
degrees of freedom are required. It should not be reformulated as
a universal prediction of eight distinct particles or as a lower
bound $m_i>m_H$ on every new mass. A three-Higgs-doublet model
provides a successful illustrative scalar realization of the
required counting.

The $SU(3)$ examples further illustrate sum-rule bookkeeping and a
model building. The benchmark with seven or eight massive vectors
predicts unsuppressed Higgs decay  ``into nothing''.

\smallskip

Acknowledgments:  S.L.C. grateful to V. V. Makarenko, V. A.
Mossolov and A.E. Shalyt-Margolin for interest to this work.

\bibliographystyle{apsrev4-2}
\bibliography{dec2}

\begin{thebibliography}{39}%
\makeatletter
\providecommand \@ifxundefined [1]{%
 \@ifx{#1\undefined}
}%
\providecommand \@ifnum [1]{%
 \ifnum #1\expandafter \@firstoftwo
 \else \expandafter \@secondoftwo
 \fi
}%
\providecommand \@ifx [1]{%
 \ifx #1\expandafter \@firstoftwo
 \else \expandafter \@secondoftwo
 \fi
}%
\providecommand \natexlab [1]{#1}%
\providecommand \enquote  [1]{``#1''}%
\providecommand \bibnamefont  [1]{#1}%
\providecommand \bibfnamefont [1]{#1}%
\providecommand \citenamefont [1]{#1}%
\providecommand \href@noop [0]{\@secondoftwo}%
\providecommand \href [0]{\begingroup \@sanitize@url \@href}%
\providecommand \@href[1]{\@@startlink{#1}\@@href}%
\providecommand \@@href[1]{\endgroup#1\@@endlink}%
\providecommand \@sanitize@url [0]{\catcode `\\12\catcode `\$12\catcode
  `\&12\catcode `\#12\catcode `\^12\catcode `\_12\catcode `\%12\relax}%
\providecommand \@@startlink[1]{}%
\providecommand \@@endlink[0]{}%
\providecommand \url  [0]{\begingroup\@sanitize@url \@url }%
\providecommand \@url [1]{\endgroup\@href {#1}{\urlprefix }}%
\providecommand \urlprefix  [0]{URL }%
\providecommand \Eprint [0]{\href }%
\providecommand \doibase [0]{https://doi.org/}%
\providecommand \selectlanguage [0]{\@gobble}%
\providecommand \bibinfo  [0]{\@secondoftwo}%
\providecommand \bibfield  [0]{\@secondoftwo}%
\providecommand \translation [1]{[#1]}%
\providecommand \BibitemOpen [0]{}%
\providecommand \bibitemStop [0]{}%
\providecommand \bibitemNoStop [0]{.\EOS\space}%
\providecommand \EOS [0]{\spacefactor3000\relax}%
\providecommand \BibitemShut  [1]{\csname bibitem#1\endcsname}%
\let\auto@bib@innerbib\@empty
\bibitem [{\citenamefont {Pauli}(1971)}]{Pauli1971}%
  \BibitemOpen
  \bibfield  {author} {\bibinfo {author} {\bibfnamefont {W.}~\bibnamefont
  {Pauli}},\ }\href@noop {} {\emph {\bibinfo {title} {Pauli Lectures on
  Physics: Vol 6, Selected Topics in Field Quantization}}}\ (\bibinfo
  {publisher} {MIT Press},\ \bibinfo {address} {Cambridge},\ \bibinfo {year}
  {1971})\BibitemShut {NoStop}%
\bibitem [{\citenamefont {Akhmedov}(2002)}]{akhmedov}%
  \BibitemOpen
  \bibfield  {author} {\bibinfo {author} {\bibfnamefont {E.~K.}\ \bibnamefont
  {Akhmedov}},\ }\href {https://arxiv.org/abs/hep-th/0204048} {\bibinfo {title}
  {Vacuum energy and relativistic invariance}} (\bibinfo {year} {2002}),\
  \Eprint {https://arxiv.org/abs/hep-th/0204048} {arXiv:hep-th/0204048
  [hep-th]} \BibitemShut {NoStop}%
\bibitem [{\citenamefont {Andrianov}\ \emph {et~al.}(2007)\citenamefont
  {Andrianov}, \citenamefont {Cannata}, \citenamefont {Giacconi} \emph
  {et~al.}}]{Andrianov2007}%
  \BibitemOpen
  \bibfield  {author} {\bibinfo {author} {\bibfnamefont {A.}~\bibnamefont
  {Andrianov}}, \bibinfo {author} {\bibfnamefont {F.}~\bibnamefont {Cannata}},
  \bibinfo {author} {\bibfnamefont {P.}~\bibnamefont {Giacconi}}, \emph
  {et~al.},\ }\href {https://doi.org/10.1016/j.physletb.2007.06.040} {\bibfield
   {journal} {\bibinfo  {journal} {Phys. Lett. B}\ }\textbf {\bibinfo {volume}
  {651}},\ \bibinfo {pages} {306} (\bibinfo {year} {2007})}\BibitemShut
  {NoStop}%
\bibitem [{\citenamefont {Albareti}\ \emph {et~al.}(2014)\citenamefont
  {Albareti}, \citenamefont {Cembranos},\ and\ \citenamefont
  {Maroto}}]{Albareti2014}%
  \BibitemOpen
  \bibfield  {author} {\bibinfo {author} {\bibfnamefont {F.~D.}\ \bibnamefont
  {Albareti}}, \bibinfo {author} {\bibfnamefont {J.~A.~R.}\ \bibnamefont
  {Cembranos}},\ and\ \bibinfo {author} {\bibfnamefont {A.~L.}\ \bibnamefont
  {Maroto}},\ }\href {https://doi.org/10.1103/physrevd.90.123509} {\bibfield
  {journal} {\bibinfo  {journal} {Phys. Rev. D}\ }\textbf {\bibinfo {volume}
  {90}},\ \bibinfo {pages} {123509} (\bibinfo {year} {2014})}\BibitemShut
  {NoStop}%
\bibitem [{\citenamefont {Kamenshchik}\ \emph {et~al.}(2007)\citenamefont
  {Kamenshchik}, \citenamefont {Tronconi}, \citenamefont {Vacca} \emph
  {et~al.}}]{Kamenshchik2007}%
  \BibitemOpen
  \bibfield  {author} {\bibinfo {author} {\bibfnamefont {A.~Y.}\ \bibnamefont
  {Kamenshchik}}, \bibinfo {author} {\bibfnamefont {A.}~\bibnamefont
  {Tronconi}}, \bibinfo {author} {\bibfnamefont {G.~P.}\ \bibnamefont {Vacca}},
  \emph {et~al.},\ }\href {https://doi.org/10.1103/physrevd.75.083514}
  {\bibfield  {journal} {\bibinfo  {journal} {Phys. Rev. D}\ }\textbf {\bibinfo
  {volume} {75}},\ \bibinfo {pages} {083514} (\bibinfo {year}
  {2007})}\BibitemShut {NoStop}%
\bibitem [{\citenamefont {Alberghi}\ \emph {et~al.}(2008)\citenamefont
  {Alberghi}, \citenamefont {Kamenshchik}, \citenamefont {Tronconi} \emph
  {et~al.}}]{alberghi2008}%
  \BibitemOpen
  \bibfield  {author} {\bibinfo {author} {\bibfnamefont {G.~L.}\ \bibnamefont
  {Alberghi}}, \bibinfo {author} {\bibfnamefont {A.~Y.}\ \bibnamefont
  {Kamenshchik}}, \bibinfo {author} {\bibfnamefont {A.}~\bibnamefont
  {Tronconi}}, \emph {et~al.},\ }\href {https://arxiv.org/abs/0804.4782}
  {\bibinfo {title} {Vacuum energy and standard model physics}} (\bibinfo
  {year} {2008}),\ \Eprint {https://arxiv.org/abs/0804.4782} {arXiv:0804.4782
  [hep-th]} \BibitemShut {NoStop}%
\bibitem [{\citenamefont {Visser}(2018)}]{Visser18}%
  \BibitemOpen
  \bibfield  {author} {\bibinfo {author} {\bibfnamefont {M.}~\bibnamefont
  {Visser}},\ }\href {https://doi.org/10.3390/particles1010010} {\bibfield
  {journal} {\bibinfo  {journal} {Particles}\ }\textbf {\bibinfo {volume}
  {1}},\ \bibinfo {pages} {138} (\bibinfo {year} {2018})}\BibitemShut {NoStop}%
\bibitem [{\citenamefont {Visser}(2019)}]{Visser2019}%
  \BibitemOpen
  \bibfield  {author} {\bibinfo {author} {\bibfnamefont {M.}~\bibnamefont
  {Visser}},\ }\href {https://doi.org/10.1016/j.physletb.2019.02.010}
  {\bibfield  {journal} {\bibinfo  {journal} {Phys. Lett. B}\ }\textbf
  {\bibinfo {volume} {791}},\ \bibinfo {pages} {43} (\bibinfo {year}
  {2019})}\BibitemShut {NoStop}%
\bibitem [{\citenamefont {Altarelli}\ and\ \citenamefont
  {Isidori}(1994)}]{altarel}%
  \BibitemOpen
  \bibfield  {author} {\bibinfo {author} {\bibfnamefont {G.}~\bibnamefont
  {Altarelli}}\ and\ \bibinfo {author} {\bibfnamefont {G.}~\bibnamefont
  {Isidori}},\ }\href
  {https://doi.org/https://doi.org/10.1016/0370-2693(94)91458-3} {\bibfield
  {journal} {\bibinfo  {journal} {Phys. Lett. B}\ }\textbf {\bibinfo {volume}
  {337}},\ \bibinfo {pages} {141} (\bibinfo {year} {1994})}\BibitemShut
  {NoStop}%
\bibitem [{\citenamefont {Frasca}(2020)}]{frasca2020}%
  \BibitemOpen
  \bibfield  {author} {\bibinfo {author} {\bibfnamefont {M.}~\bibnamefont
  {Frasca}},\ }\href {https://arxiv.org/abs/1903.03049} {\bibinfo {title}
  {{Exact solutions to the sector of the Standard Model Higgs}}} (\bibinfo
  {year} {2020}),\ \Eprint {https://arxiv.org/abs/1903.03049} {arXiv:1903.03049
  [hep-ph]} \BibitemShut {NoStop}%
\bibitem [{\citenamefont {Popovic}(2002)}]{popovic2002}%
  \BibitemOpen
  \bibfield  {author} {\bibinfo {author} {\bibfnamefont {M.~B.}\ \bibnamefont
  {Popovic}},\ }\href {https://arxiv.org/abs/hep-ph/0204345} {\bibinfo {title}
  {{The standard model hierarchy, fine-tuning, and negativity of the Higgs mass
  squared}}} (\bibinfo {year} {2002}),\ \Eprint
  {https://arxiv.org/abs/hep-ph/0204345} {arXiv:hep-ph/0204345 [hep-ph]}
  \BibitemShut {NoStop}%
\bibitem [{\citenamefont {Bass}\ and\ \citenamefont
  {Krzysiak}(2020)}]{BASS2020135351}%
  \BibitemOpen
  \bibfield  {author} {\bibinfo {author} {\bibfnamefont {S.~D.}\ \bibnamefont
  {Bass}}\ and\ \bibinfo {author} {\bibfnamefont {J.}~\bibnamefont
  {Krzysiak}},\ }\href
  {https://doi.org/https://doi.org/10.1016/j.physletb.2020.135351} {\bibfield
  {journal} {\bibinfo  {journal} {Phys. Lett. B}\ }\textbf {\bibinfo {volume}
  {803}},\ \bibinfo {pages} {135351} (\bibinfo {year} {2020})}\BibitemShut
  {NoStop}%
\bibitem [{\citenamefont {Banerjee}\ \emph {et~al.}(2024)\citenamefont
  {Banerjee}, \citenamefont {Englert},\ and\ \citenamefont
  {Naskar}}]{PhysRevD055010}%
  \BibitemOpen
  \bibfield  {author} {\bibinfo {author} {\bibfnamefont {U.}~\bibnamefont
  {Banerjee}}, \bibinfo {author} {\bibfnamefont {C.}~\bibnamefont {Englert}},\
  and\ \bibinfo {author} {\bibfnamefont {W.}~\bibnamefont {Naskar}},\ }\href
  {https://doi.org/10.1103/PhysRevD.110.055010} {\bibfield  {journal} {\bibinfo
   {journal} {Phys. Rev. D}\ }\textbf {\bibinfo {volume} {110}},\ \bibinfo
  {pages} {055010} (\bibinfo {year} {2024})}\BibitemShut {NoStop}%
\bibitem [{\citenamefont {Degrassi}\ \emph {et~al.}(2012)\citenamefont
  {Degrassi}, \citenamefont {Di~Vita}, \citenamefont {Elias-Miro} \emph
  {et~al.}}]{Degrassi2012}%
  \BibitemOpen
  \bibfield  {author} {\bibinfo {author} {\bibfnamefont {G.}~\bibnamefont
  {Degrassi}}, \bibinfo {author} {\bibfnamefont {S.}~\bibnamefont {Di~Vita}},
  \bibinfo {author} {\bibfnamefont {J.}~\bibnamefont {Elias-Miro}}, \emph
  {et~al.},\ }\href {https://doi.org/10.1007/jhep08(2012)098} {\bibfield
  {journal} {\bibinfo  {journal} {J. High Ener. Phys.}\ }\textbf {\bibinfo
  {volume} {2012}},\ \bibinfo {pages} {098} (\bibinfo {year}
  {2012})}\BibitemShut {NoStop}%
\bibitem [{\citenamefont {Zoller}(2014)}]{zoller2014}%
  \BibitemOpen
  \bibfield  {author} {\bibinfo {author} {\bibfnamefont {M.~F.}\ \bibnamefont
  {Zoller}},\ }\href {https://arxiv.org/abs/1411.2843} {\bibinfo {title}
  {Standard model beta-functions to three-loop order and vacuum stability}}
  (\bibinfo {year} {2014}),\ \Eprint {https://arxiv.org/abs/1411.2843}
  {arXiv:1411.2843 [hep-ph]} \BibitemShut {NoStop}%
\bibitem [{\citenamefont {Elias-Miro}\ \emph {et~al.}(2012)\citenamefont
  {Elias-Miro}, \citenamefont {Espinosa}, \citenamefont {Giudice} \emph
  {et~al.}}]{Elia2012}%
  \BibitemOpen
  \bibfield  {author} {\bibinfo {author} {\bibfnamefont {J.}~\bibnamefont
  {Elias-Miro}}, \bibinfo {author} {\bibfnamefont {J.~R.}\ \bibnamefont
  {Espinosa}}, \bibinfo {author} {\bibfnamefont {G.~F.}\ \bibnamefont
  {Giudice}}, \emph {et~al.},\ }\href
  {https://doi.org/10.1016/j.physletb.2012.02.013} {\bibfield  {journal}
  {\bibinfo  {journal} {Phys. Lett. B}\ }\textbf {\bibinfo {volume} {709}},\
  \bibinfo {pages} {222} (\bibinfo {year} {2012})}\BibitemShut {NoStop}%
\bibitem [{\citenamefont {Isidori}\ \emph {et~al.}(2001)\citenamefont
  {Isidori}, \citenamefont {Ridolfi},\ and\ \citenamefont
  {Strumia}}]{ISIDORI2001387}%
  \BibitemOpen
  \bibfield  {author} {\bibinfo {author} {\bibfnamefont {G.}~\bibnamefont
  {Isidori}}, \bibinfo {author} {\bibfnamefont {G.}~\bibnamefont {Ridolfi}},\
  and\ \bibinfo {author} {\bibfnamefont {A.}~\bibnamefont {Strumia}},\ }\href
  {https://doi.org/https://doi.org/10.1016/S0550-3213(01)00302-9} {\bibfield
  {journal} {\bibinfo  {journal} {Nucl. Phys. B}\ }\textbf {\bibinfo {volume}
  {609}},\ \bibinfo {pages} {387} (\bibinfo {year} {2001})}\BibitemShut
  {NoStop}%
\bibitem [{\citenamefont {Buttazzo}\ \emph {et~al.}(2013)\citenamefont
  {Buttazzo}, \citenamefont {Degrassi}, \citenamefont {Giardino} \emph
  {et~al.}}]{Buttazzo2013}%
  \BibitemOpen
  \bibfield  {author} {\bibinfo {author} {\bibfnamefont {D.}~\bibnamefont
  {Buttazzo}}, \bibinfo {author} {\bibfnamefont {G.}~\bibnamefont {Degrassi}},
  \bibinfo {author} {\bibfnamefont {P.~P.}\ \bibnamefont {Giardino}}, \emph
  {et~al.},\ }\href {https://doi.org/10.1007/jhep12(2013)089} {\bibfield
  {journal} {\bibinfo  {journal} {J. High Energy Phys.}\ }\textbf {\bibinfo
  {volume} {2013}}\bibinfo  {number} { (12)},\ \bibinfo {pages}
  {089}}\BibitemShut {NoStop}%
\bibitem [{\citenamefont {Veltman}(1981)}]{Velt}%
  \BibitemOpen
\bibfield  {number} {  }\bibfield  {author} {\bibinfo {author} {\bibfnamefont
  {M.~J.~G.}\ \bibnamefont {Veltman}},\ }\href
  {https://www.actaphys.uj.edu.pl/R/12/5/429/pdf} {\bibfield  {journal}
  {\bibinfo  {journal} {Acta Phys. Polon. B}\ }\textbf {\bibinfo {volume}
  {12}},\ \bibinfo {pages} {437} (\bibinfo {year} {1981})}\BibitemShut
  {NoStop}%
\bibitem [{\citenamefont {Bian}(2013)}]{Bian2013}%
  \BibitemOpen
  \bibfield  {author} {\bibinfo {author} {\bibfnamefont {L.}~\bibnamefont
  {Bian}},\ }\href {https://doi.org/10.1103/physrevd.88.056022} {\bibfield
  {journal} {\bibinfo  {journal} {Phys. Rev. D}\ }\textbf {\bibinfo {volume}
  {88}},\ \bibinfo {pages} {056022} (\bibinfo {year} {2013})}\BibitemShut
  {NoStop}%
\bibitem [{\citenamefont {Das}\ and\ \citenamefont
  {Kumar}(2023)}]{PhysRevD035048}%
  \BibitemOpen
  \bibfield  {author} {\bibinfo {author} {\bibfnamefont {J.}~\bibnamefont
  {Das}}\ and\ \bibinfo {author} {\bibfnamefont {N.}~\bibnamefont {Kumar}},\
  }\href {https://doi.org/10.1103/PhysRevD.108.035048} {\bibfield  {journal}
  {\bibinfo  {journal} {Phys. Rev. D}\ }\textbf {\bibinfo {volume} {108}},\
  \bibinfo {pages} {035048} (\bibinfo {year} {2023})}\BibitemShut {NoStop}%
\bibitem [{\citenamefont {Mondragyn}\ \emph {et~al.}(2021)\citenamefont
  {Mondragyn}, \citenamefont {Patellis},\ and\ \citenamefont
  {Zoupanos}}]{Mondrag2021}%
  \BibitemOpen
  \bibfield  {author} {\bibinfo {author} {\bibfnamefont {M.}~\bibnamefont
  {Mondragyn}}, \bibinfo {author} {\bibfnamefont {G.}~\bibnamefont
  {Patellis}},\ and\ \bibinfo {author} {\bibfnamefont {G.}~\bibnamefont
  {Zoupanos}},\ }\href {https://doi.org/10.5506/aphyspolb.52.669} {\bibfield
  {journal} {\bibinfo  {journal} {Acta Phys. Polon. B}\ }\textbf {\bibinfo
  {volume} {52}},\ \bibinfo {pages} {669} (\bibinfo {year} {2021})}\BibitemShut
  {NoStop}%
\bibitem [{\citenamefont {Masina}\ and\ \citenamefont
  {Quiros}(2013)}]{Masina2013}%
  \BibitemOpen
  \bibfield  {author} {\bibinfo {author} {\bibfnamefont {I.}~\bibnamefont
  {Masina}}\ and\ \bibinfo {author} {\bibfnamefont {M.}~\bibnamefont
  {Quiros}},\ }\href {https://doi.org/10.1103/physrevd.88.093003} {\bibfield
  {journal} {\bibinfo  {journal} {Phys. Rev. D}\ }\textbf {\bibinfo {volume}
  {88}},\ \bibinfo {pages} {093003} (\bibinfo {year} {2013})}\BibitemShut
  {NoStop}%
\bibitem [{\citenamefont {Cherkas}\ and\ \citenamefont
  {Kalashnikov}(2019)}]{Vesti}%
  \BibitemOpen
  \bibfield  {author} {\bibinfo {author} {\bibfnamefont {S.~L.}\ \bibnamefont
  {Cherkas}}\ and\ \bibinfo {author} {\bibfnamefont {V.~L.}\ \bibnamefont
  {Kalashnikov}},\ }\href {https://doi.org/10.29235/1561-2430-2019-55-1-83-96}
  {\bibfield  {journal} {\bibinfo  {journal} {Proc. Natl. Acad. Sci. Belarus,
  Ser. Phys.-Math.}\ }\textbf {\bibinfo {volume} {55}},\ \bibinfo {pages} {83}
  (\bibinfo {year} {2019})}\BibitemShut {NoStop}%
\bibitem [{\citenamefont {Haridasu}\ \emph {et~al.}(2020)\citenamefont
  {Haridasu}, \citenamefont {Cherkas},\ and\ \citenamefont
  {Kalashnikov}}]{Haridasu2020}%
  \BibitemOpen
  \bibfield  {author} {\bibinfo {author} {\bibfnamefont {B.~S.}\ \bibnamefont
  {Haridasu}}, \bibinfo {author} {\bibfnamefont {S.~L.}\ \bibnamefont
  {Cherkas}},\ and\ \bibinfo {author} {\bibfnamefont {V.~L.}\ \bibnamefont
  {Kalashnikov}},\ }\href
  {https://doi.org/https://doi.org/10.1002/prop.202000047} {\bibfield
  {journal} {\bibinfo  {journal} {Fortschr. Phys.}\ }\textbf {\bibinfo {volume}
  {68}},\ \bibinfo {pages} {2000047} (\bibinfo {year} {2020})}\BibitemShut
  {NoStop}%
\bibitem [{\citenamefont {Feranchuk}\ and\ \citenamefont
  {Komarov}(1982)}]{fer1982211}%
  \BibitemOpen
  \bibfield  {author} {\bibinfo {author} {\bibfnamefont {I.}~\bibnamefont
  {Feranchuk}}\ and\ \bibinfo {author} {\bibfnamefont {L.}~\bibnamefont
  {Komarov}},\ }\href
  {https://doi.org/https://doi.org/10.1016/0375-9601(82)90229-8} {\bibfield
  {journal} {\bibinfo  {journal} {Phys. Lett. A}\ }\textbf {\bibinfo {volume}
  {88}},\ \bibinfo {pages} {211} (\bibinfo {year} {1982})}\BibitemShut
  {NoStop}%
\bibitem [{\citenamefont {Birrell}\ and\ \citenamefont
  {Davis}(1982)}]{Birrel1982}%
  \BibitemOpen
  \bibfield  {author} {\bibinfo {author} {\bibfnamefont {N.~D.}\ \bibnamefont
  {Birrell}}\ and\ \bibinfo {author} {\bibfnamefont {P.~C.~W.}\ \bibnamefont
  {Davis}},\ }\href@noop {} {\emph {\bibinfo {title} {{Quantum Fields in Curved
  Space}}}}\ (\bibinfo  {publisher} {Cambridge University Press},\ \bibinfo
  {year} {1982})\BibitemShut {NoStop}%
\bibitem [{\citenamefont {Maggiore}(2011)}]{Maggiore2011}%
  \BibitemOpen
  \bibfield  {author} {\bibinfo {author} {\bibfnamefont {M.}~\bibnamefont
  {Maggiore}},\ }\href {https://doi.org/10.1103/physrevd.83.063514} {\bibfield
  {journal} {\bibinfo  {journal} {Phys. Rev. D}\ }\textbf {\bibinfo {volume}
  {83}},\ \bibinfo {pages} {063514} (\bibinfo {year} {2011})}\BibitemShut
  {NoStop}%
\bibitem [{\citenamefont {Khlopov}(2018)}]{khlopov2018}%
  \BibitemOpen
  \bibfield  {author} {\bibinfo {author} {\bibfnamefont {M.~Y.}\ \bibnamefont
  {Khlopov}},\ }\href {https://arxiv.org/abs/1811.09222} {\bibinfo {title}
  {Beyond the standard models of particle physics and cosmology}} (\bibinfo
  {year} {2018}),\ \Eprint {https://arxiv.org/abs/1811.09222} {arXiv:1811.09222
  [astro-ph.CO]} \BibitemShut {NoStop}%
\bibitem [{\citenamefont {Khlopov}(2021)}]{Khlopov2021xnw}%
  \BibitemOpen
  \bibfield  {author} {\bibinfo {author} {\bibfnamefont {M.}~\bibnamefont
  {Khlopov}},\ }\href {https://doi.org/10.1016/j.ppnp.2020.103824} {\bibfield
  {journal} {\bibinfo  {journal} {Prog. Part. Nucl. Phys.}\ }\textbf {\bibinfo
  {volume} {116}},\ \bibinfo {pages} {103824} (\bibinfo {year}
  {2021})}\BibitemShut {NoStop}%
\bibitem [{\citenamefont {Swiezewska}(2016)}]{Swiezewska}%
  \BibitemOpen
  \bibfield  {author} {\bibinfo {author} {\bibfnamefont {B.~N.}\ \bibnamefont
  {Swiezewska}},\ }\emph {\bibinfo {title} {Higgs boson and vacuum stability in
  models with extended scalar sector}},\ \href
  {https://inspirehep.net/files/80234ec8ead6689f431edda94ca39fda} {Ph.D.
  thesis},\ \bibinfo  {school} {Warsaw University}, \bibinfo {address} {Warsaw}
  (\bibinfo {year} {2016})\BibitemShut {NoStop}%
\bibitem [{\citenamefont {Antusch}\ \emph {et~al.}(2019)\citenamefont
  {Antusch}, \citenamefont {Fischer}, \citenamefont {Hammad} \emph
  {et~al.}}]{Antusch2019}%
  \BibitemOpen
  \bibfield  {author} {\bibinfo {author} {\bibfnamefont {S.}~\bibnamefont
  {Antusch}}, \bibinfo {author} {\bibfnamefont {O.}~\bibnamefont {Fischer}},
  \bibinfo {author} {\bibfnamefont {A.}~\bibnamefont {Hammad}}, \emph
  {et~al.},\ }\href {https://doi.org/10.1007/jhep02(2019)157} {\bibfield
  {journal} {\bibinfo  {journal} {J. High Ener. Phys.}\ }\textbf {\bibinfo
  {volume} {2019}},\ \bibinfo {pages} {157} (\bibinfo {year}
  {2019})}\BibitemShut {NoStop}%
\bibitem [{\citenamefont {Coleppa}\ \emph {et~al.}(2026)\citenamefont
  {Coleppa}, \citenamefont {Khanna},\ and\ \citenamefont
  {Krishna}}]{Coleppa2026}%
  \BibitemOpen
  \bibfield  {author} {\bibinfo {author} {\bibfnamefont {B.}~\bibnamefont
  {Coleppa}}, \bibinfo {author} {\bibfnamefont {A.}~\bibnamefont {Khanna}},\
  and\ \bibinfo {author} {\bibfnamefont {G.~B.}\ \bibnamefont {Krishna}},\
  }\href {https://doi.org/10.1140/epjc/s10052-026-15413-9} {\bibfield
  {journal} {\bibinfo  {journal} {Eur. Phys. J. C}\ }\textbf {\bibinfo {volume}
  {86}},\ \bibinfo {pages} {260} (\bibinfo {year} {2026})}\BibitemShut
  {NoStop}%
\bibitem [{\citenamefont {Bao}\ \emph {et~al.}(2015)\citenamefont {Bao},
  \citenamefont {Liu},\ and\ \citenamefont {Wu}}]{Bao2015}%
  \BibitemOpen
  \bibfield  {author} {\bibinfo {author} {\bibfnamefont {S.-S.}\ \bibnamefont
  {Bao}}, \bibinfo {author} {\bibfnamefont {Z.}~\bibnamefont {Liu}},\ and\
  \bibinfo {author} {\bibfnamefont {Y.-L.}\ \bibnamefont {Wu}},\ }\href
  {https://arxiv.org/abs/1505.03583} {\bibinfo {title} {{${SU}(3)_F$ Gauge
  Family Model and New Symmetry Breaking Scale From FCNC Processes}}} (\bibinfo
  {year} {2015}),\ \Eprint {https://arxiv.org/abs/1505.03583} {arXiv:1505.03583
  [hep-ph]} \BibitemShut {NoStop}%
\bibitem [{\citenamefont {Grinstein}\ \emph {et~al.}(2010)\citenamefont
  {Grinstein}, \citenamefont {Redi},\ and\ \citenamefont
  {Villadoro}}]{Grinstein2010}%
  \BibitemOpen
  \bibfield  {author} {\bibinfo {author} {\bibfnamefont {B.}~\bibnamefont
  {Grinstein}}, \bibinfo {author} {\bibfnamefont {M.}~\bibnamefont {Redi}},\
  and\ \bibinfo {author} {\bibfnamefont {G.}~\bibnamefont {Villadoro}},\ }\href
  {https://arxiv.org/abs/1009.2049} {\bibinfo {title} {{Low Scale Flavor Gauge
  Symmetries}}} (\bibinfo {year} {2010}),\ \Eprint
  {https://arxiv.org/abs/1009.2049} {arXiv:1009.2049 [hep-ph]} \BibitemShut
  {NoStop}%
\bibitem [{\citenamefont {Baek}\ \emph {et~al.}(2012)\citenamefont {Baek},
  \citenamefont {Ko}, \citenamefont {Park},\ and\ \citenamefont
  {Senaha}}]{Baek2013}%
  \BibitemOpen
  \bibfield  {author} {\bibinfo {author} {\bibfnamefont {S.}~\bibnamefont
  {Baek}}, \bibinfo {author} {\bibfnamefont {P.}~\bibnamefont {Ko}}, \bibinfo
  {author} {\bibfnamefont {W.-I.}\ \bibnamefont {Park}},\ and\ \bibinfo
  {author} {\bibfnamefont {E.}~\bibnamefont {Senaha}},\ }\href
  {https://arxiv.org/abs/1212.2131} {\bibinfo {title} {{Higgs Portal Vector
  Dark Matter: Revisited}}} (\bibinfo {year} {2012}),\ \Eprint
  {https://arxiv.org/abs/1212.2131} {arXiv:1212.2131 [hep-ph]} \BibitemShut
  {NoStop}%
\bibitem [{\citenamefont {Karam}\ and\ \citenamefont
  {Tamvakis}(2016)}]{Karam2016}%
  \BibitemOpen
  \bibfield  {author} {\bibinfo {author} {\bibfnamefont {A.}~\bibnamefont
  {Karam}}\ and\ \bibinfo {author} {\bibfnamefont {K.}~\bibnamefont
  {Tamvakis}},\ }\href {https://arxiv.org/abs/1607.01001} {\bibinfo {title}
  {{Dark Matter from a Classically Scale-Invariant ${SU}(3)_X$}}} (\bibinfo
  {year} {2016}),\ \Eprint {https://arxiv.org/abs/1607.01001} {arXiv:1607.01001
  [hep-ph]} \BibitemShut {NoStop}%
\bibitem [{\citenamefont {{ATLAS Collaboration}}(2023)}]{ATLASInvisible2023}%
  \BibitemOpen
  \bibfield  {author} {\bibinfo {author} {\bibnamefont {{ATLAS
  Collaboration}}},\ }\href {https://arxiv.org/abs/2301.10731} {\bibinfo
  {title} {{Combination of searches for invisible decays of the Higgs boson
  using 139 fb$^{-1}$ of proton-proton collision data at $\sqrt{s}=13$ TeV
  collected with the ATLAS experiment}}} (\bibinfo {year} {2023}),\ \Eprint
  {https://arxiv.org/abs/2301.10731} {arXiv:2301.10731 [hep-ex]} \BibitemShut
  {NoStop}%
\bibitem [{\citenamefont {{ATLAS Collaboration}}(2024)}]{ATLASProperties2024}%
  \BibitemOpen
  \bibfield  {author} {\bibinfo {author} {\bibnamefont {{ATLAS
  Collaboration}}},\ }\href {https://arxiv.org/abs/2404.05498} {\bibinfo
  {title} {{Characterising the Higgs boson with ATLAS data from Run 2 of the
  LHC}}} (\bibinfo {year} {2024}),\ \Eprint {https://arxiv.org/abs/2404.05498}
  {arXiv:2404.05498 [hep-ex]} \BibitemShut {NoStop}%
\end{thebibliography}%
\end{document}